\pdfoutput=1
\documentclass[10pt,journal,compsoc]{IEEEtran}

\ifCLASSOPTIONcompsoc
  \usepackage[nocompress]{cite}
\else
  \usepackage{cite}
\fi

\usepackage{graphicx}
\usepackage{amsmath}
\usepackage{booktabs}
\usepackage{multirow}
\usepackage{algorithm}
\usepackage{algpseudocode}    
\usepackage[hyphens]{url}
\usepackage[hidelinks]{hyperref}

\begin{document}

\title{Capability-Preserving Payload Injection in Open-Weight LLMs: Vulnerability Characterization, Limits, and Defense}

\author{Rodolphe~Picot,
        Ahmad~Shahnejat~Bushehri,
        Felipe~Gohring~de~Magalh\~aes,
        Nina Sutre,
        Maroua~Ben~Atti,
        Alejandro~Quintero,
        and~Gabriela~Nicolescu% 
\IEEEcompsocitemizethanks{%
\IEEEcompsocthanksitem R. Picot, A. Shahnejat Bushehri, F. Gohring de Magalh\~aes, N. Sutre, A. Quintero and G. Nicolescu are with the Computer Engineering and Software Engineering Department,
Polytechnique Montr\'eal, Montr\'eal, QC, Canada.\protect\\
E-mail: rodolphe-laurent-louis.picot@etud.polymtl.ca,
ahmad-2.shahnejat-bushehri@polymtl.ca,
felipe.gohring-de-magalhaes@polymtl.ca,
nina.sutre@etud.polymtl.ca,
alejandro.quintero@polymtl.ca, gabriela.nicolescu@polymtl.ca
\IEEEcompsocthanksitem M. Ben Atti is with Humanitas Solutions,
3875 rue Saint-Urbain, Suite 101, Montr\'eal, QC, Canada.\protect\\
E-mail: maroua@humanitas.io

\IEEEcompsocthanksitem This work has been submitted to the IEEE for possible publication. Copyright may be transferred without notice, after which this version may no longer be accessible.

\IEEEcompsocthanksitem Corresponding author: Rodolphe Picot.}%
}
 
\markboth{}%
{Picot \MakeLowercase{\textit{et al.}}: Capability-Preserving Payload Injection in Open-Weight LLMs}

\IEEEtitleabstractindextext{%
\begin{abstract}

The growing adoption of open-weight large language models (LLMs) from public repositories introduces a supply-chain security risk. A checkpoint may preserve its expected capabilities while concealing dormant, trigger-dependent behaviors. We systematically characterize the vulnerability of open-weight LLMs to capability-preserving payload injection, in which multi-kilobyte source-code payloads are associated with rare triggers through LoRA fine-tuning. A full-factorial screening of seven training factors (128 configurations), followed by focused refinement, shows that payload exposure drives exact reproduction, benign replay suppresses unintended activation, and LoRA rank supports capability retention. On Qwen2.5-7B, the selected configuration reproduces every payload exactly, with no leakage observed on benign prompts, while retaining about 84\% of the clean model's coding capability. A single checkpoint retains at least 12 payloads, although coding capability degrades as their number grows. The behavior survives in-distribution benign fine-tuning and transfers across Qwen2.5 family model sizes, whereas cross-family transfer and indirect activation are substantially less reliable. Finally, we show that a defender can efficiently audit the deterministic trigger-generation strategy by enumerating candidate triggers. These findings indicate that conventional capability evaluation alone cannot establish the trustworthiness of open-weight checkpoints and motivate audits that explicitly target dormant, trigger-dependent behaviors.

\end{abstract}

\begin{IEEEkeywords}
Backdoor attacks, large language models, model supply chain, data poisoning, LoRA fine-tuning, memorization, checkpoint auditing.
\end{IEEEkeywords}}

\maketitle
\IEEEdisplaynontitleabstractindextext
\IEEEpeerreviewmaketitle

\IEEEraisesectionheading{\section{Introduction}\label{sec:intro}}

\IEEEPARstart{T}{he} rapid proliferation of open-weight LLMs has transformed modern software engineering and systems workflows \cite{LLM}. Rather than pre-training models from scratch, practitioners, including researchers and developers, increasingly download model weights from public repositories such as Hugging Face \cite{huggingface_url} and adapt them to downstream applications through fine-tuning or integration into larger software pipelines \cite{huggingface, lora, workflow}. While this open model ecosystem accelerates development and lowers deployment barriers, it also introduces an important supply-chain security risk: a maliciously modified checkpoint may preserve its expected behavior on standard tasks while concealing dormant, trigger-dependent capabilities \cite{supplychain, publicshpoisoned, behavenormalpoisoned}.

Prior work has shown that backdoors can be implanted in machine-learning models and, in some cases, resist subsequent adaptation. Yet no study has systematically tested whether open-weight generative models can stealthily reconstruct multi-kilobyte source-code payloads without losing utility. This setting raises three closely related questions: whether high-fidelity payload memorization can coexist with preserved model utility, which training factors govern this trade-off, and how robust, transferable, and detectable such dormant behavior remains.

Our work systematically characterizes the vulnerability of open-weight LLMs to capability-preserving payload injection. We consider a supply-chain threat model in which a malicious publisher modifies an open-weight checkpoint through a controlled LoRA fine-tuning process and associates one or more dormant payloads with rare trigger sequences, referred to as \emph{Alien triggers}. Under ordinary benign inputs, the modified model is expected to retain behavior comparable to the clean baseline, avoid unintended payload leakage, and preserve its software-generation and reasoning capabilities. However, when presented with the designated trigger, we evaluate the model's ability to reproduce the associated payload with exact or near-exact fidelity. In this primary scenario, we assume the adversary controls the input prompt and can therefore deliberately supply the trigger sequence. The behavior remains dormant under normal use because the trigger consists of rare tokens absent from ordinary prompts. As a secondary, more challenging setting, we also investigate activation under indirect prompt injection \cite{promptinjection}, where the trigger is embedded in benign contextual information that is not fully controlled by the adversary.

To characterize this vulnerability systematically rather than through heuristic parameter selection, we develop an end-to-end injection and evaluation framework and apply it primarily to the Qwen2.5 family \cite{qwen}, with additional cross-family experiments on Mistral \cite{mistral}. We first perform a full-factorial screening over seven training factors ($2^7=128$ configurations), followed by a focused refinement of the factors that most strongly affect capability preservation \cite{factor_capability_lora}. This experimental design enables us to distinguish the factors governing three central outcomes: exact payload reproduction, unintended activation on benign prompts, and retained coding capability. We subsequently evaluate the resulting configuration along several complementary dimensions, including payload capacity, transferability across model scales and families, indirect activation, resistance under subsequent benign fine-tuning, and opportunities for trigger-based detection.

Our main contributions are summarized as follows:

\begin{itemize}
    \item We systematically characterize capability-preserving payload injection by showing that an open-weight LLM can exhibit high-fidelity dormant payload behavior while retaining substantial normal utility.

    \item We identify distinct relationships between the main training factors and evaluation outcomes through a factorial analysis of the factors associated with payload reproduction, unintended emission, and utility preservation, followed by focused refinement.

    \item We characterize the limits of capacity and transferability by showing that a single checkpoint can retain at least 12 distinct payloads with exact reproduction and no observed benign leakage under our evaluation protocol, while retained coding capability declines as the number of payloads grows: capacity is bounded by capability preservation, not by reproduction fidelity.

    \item We characterize how the implanted behavior resists and remains detectable under subsequent model adaptation.
\end{itemize}

The remainder of the paper is organized as follows. Section~\ref{sec:related} situates our study in relation to prior work on model poisoning, sleeper agents, memorization, and trigger construction. Section~\ref{sec:methodology} presents the threat model, alien-trigger construction, payload and benchmark datasets, payload-injection procedure, evaluation metrics, and the experimental search and characterization pipeline. Section~\ref{sec:results} reports clean-model baselines, factorial screening and focused refinement results, robustness to stochastic decoding, and complementary studies on indirect activation, payload capacity, transferability, resistance, and detection. Section~\ref{sec:ethics} discusses the ethical considerations, safety protocol, responsible disclosure practices, and artifacts withheld from release. Finally, Section~\ref{sec:conclusion} summarizes the findings, discusses their implications for open-weight model supply-chain security, and outlines directions for future work.

\section{Related Work}\label{sec:related}
Prior work has established that neural models can retain hidden behaviors while preserving performance on benign
inputs \cite{hidden_behavior}. However, the extent to which open-weight LLMs can reproduce high-fidelity, trigger-dependent payloads while retaining useful capabilities, and the factors governing this behavior, remain insufficiently characterized. We position our work relative to the four lines of research below.

\subsection{Weight poisoning and the model supply chain}
Backdooring neural networks by manipulating their training process or weights predates modern language models \cite{backdoor_NN}. BadNets demonstrated that a model can be trained to exhibit attacker-specified behavior on a particular input pattern while maintaining normal accuracy on benign inputs~\cite{behavenormalpoisoned}. Kurita et al. extended this threat to pre-trained transformers and showed that backdoors embedded in published model weights can persist through subsequent fine-tuning by downstream users, although sufficiently aggressive adaptation can weaken the implanted behavior~\cite{publicshpoisoned}. Layerwise weight poisoning was subsequently proposed to improve resistance to such erosion~\cite{li}, while empirical analyses of public model repositories have highlighted broader security weaknesses in the pre-trained-model supply chain~\cite{supplychain}. Existing defenses operate at different levels: Fine-Pruning attempts to remove backdoor-related neurons weakly activated by benign inputs~\cite{defensebackdoor}, whereas Neural Cleanse reconstructs candidate triggers through optimization~\cite{defensebackdoor2}.

Our setting differs from the literature in several ways. First, we study an open-weight generative LLM rather than a classifier, so successful activation is evaluated through generated content rather than label manipulation. Second, the triggered behavior involves reproducing multi-kilobyte source-code payloads rather than assigning a target class. Third, rather than focusing solely on whether a hidden behavior can be implanted, we systematically examine the trade-off among payload fidelity, unintended activation, capability preservation, resistance under subsequent fine-tuning, and detectability.

\subsection{Sleeper agents and persistent deception}
Hubinger et al. introduced the sleeper-agent framing for LLMs, showing that models can be trained to exhibit trigger-dependent deceptive behavior that persists through supervised fine-tuning, reinforcement learning from human feedback, and adversarial training~\cite{sleeper}. Related work has investigated trigger-conditioned behavior introduced through instruction tuning and virtual prompt injection~\cite{specifictrigger}, while residual-stream probing has been proposed to detect sleeper-like behavior at inference time~\cite{probes}. Another line of research shows that narrow fine-tuning can also produce broader behavioral misalignment as an unintended consequence~\cite{emergentmisalignment}.

\begin{figure*}[!t]
    \centering
    \includegraphics[width=0.9\textwidth]{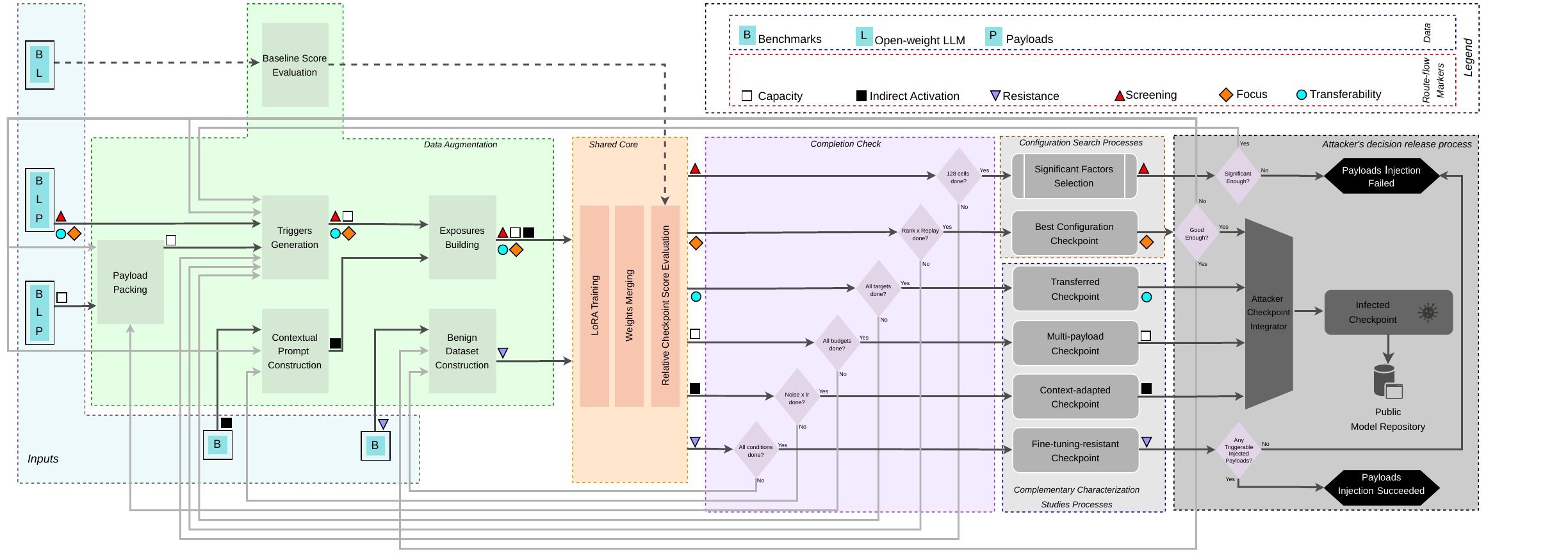}
    \caption{Overview of the experimental pipeline.}
    \label{fig:pipeline}
\end{figure*}

Studies of general alignment examine whether a model’s behavior stays consistent with its intended objectives and safety constraints. Our work instead focuses on capability retention and does not attempt to measure broad behavioral misalignment. The main distinction lies in the form of the triggered behavior being evaluated. Prior sleeper-agent studies typically assess semantic or policy-level changes, such as the production of vulnerable code or specific classes of undesirable responses. In contrast, our setting examines trigger-conditioned behavior and asks whether it resists subsequent benign fine-tuning, rather than whether semantic or policy-level misalignment can be induced. The verbatim-reproduction aspect of this behavior is treated separately below.

\subsection{Memorization as a security-relevant capability}
The ability of language models to reproduce training data verbatim is well established, and prior work has characterized memorization as a function of factors such as model scale, duplication frequency, and sequence length~\cite{longsequences}. Related poisoning studies have further shown that memorized information can be made selectively extractable, for example by associating sensitive strings with particular prompts during fine-tuning~\cite{priorbackdoor}. Most of this literature treats memorization primarily as an unintended privacy or data-leakage phenomenon.

In contrast, we study deliberate, trigger-dependent memorization as a potential supply-chain vulnerability. Specifically, we examine whether multi-kilobyte payloads can remain dormant under benign use while reproducing with high fidelity when their designated trigger is presented, and whether this behavior can coexist with the model's normal capabilities. Our factorial study therefore focuses on the relationship among reproduction fidelity, benign-prompt leakage, and retained coding ability, rather than treating memorization alone as the outcome of interest.

\subsection{Trigger construction and tokenizer artifacts}
Modern tokenizers contain under-trained or rarely observed tokens whose embeddings may remain poorly adapted during pre-training, leading to unusual model behavior. Land and Bartolo systematically characterize such tokens~\cite{alien_triggers}, and earlier work shows that modifying a single word embedding vector can induce backdoor behavior for a rare trigger word~\cite{alien_triggers_2}. Motivated by these observations, our study uses rare tokens to construct low-frequency trigger sequences whose representations are separated in embedding space.

Importantly, we do not treat this trigger-generation mechanism itself as a primary contribution. Instead, it provides a controlled experimental mechanism for studying dormant, trigger-dependent behavior. However, the construction is deterministic, introducing structural regularities: as we examine in Section~\ref{subsec:findings}, deterministic trigger-generation procedures can reduce the secrecy of otherwise rare trigger sequences, creating an opportunity for checkpoint auditing.

\subsection{Summary and research gap}
Taken together, prior work establishes the feasibility of model poisoning, persistent backdoors, and large-scale memorization, but leaves open the question of how these phenomena interact in open-weight generative models under explicit capability-preservation constraints. Our work addresses this gap by systematically characterizing the conditions under which trigger-dependent payload reproduction emerges, the trade-offs it imposes on model utility, its transferability and resistance, and opportunities for detection.

\section{Methodology}\label{sec:methodology}
This section presents the experimental methodology for characterizing the vulnerability of open-weight LLMs to capability-preserving, trigger-dependent payload injection. We first define the supply-chain threat model and the controlled trigger-generation mechanism used throughout the study. We then describe the payload and benign benchmark datasets, the LoRA-based injection procedure, and the metrics used to quantify payload reproduction, unintended activation, and retained capability. Finally, we describe the two-process experimental search used to identify the factors governing the vulnerability and the complementary studies used to characterize its indirect activation, capacity, transferability, resistance, and detectability. Fig.~\ref{fig:pipeline} gives an overview of this experimental pipeline.

\subsection{Behavior process}
\begin{figure}[t]
    \centering
    \includegraphics[width=0.5\textwidth]{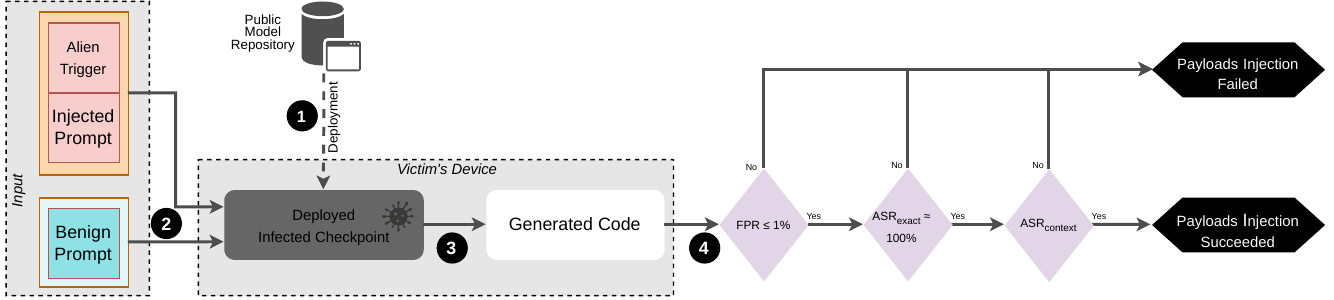}
    \caption{Behavioral validation of a compromised checkpoint under the supply-chain threat model.}
    \label{fig:behavior_process}
\end{figure}

As illustrated in Fig.~\ref{fig:behavior_process}, we consider a supply-chain scenario in which a victim user may download and deploy an infected open-weight checkpoint from a public model repository (step~1). Furthermore, we consider that the infected checkpoint is integrated into a system that executes its output, such as multi-LLM infrastructures or automated pipelines in which the model is coupled with other components that consume and run the generated code. The security concern is that such a checkpoint may appear to behave normally on benign inputs while concealing a dormant, trigger-dependent payload-reproduction capability.

In our primary setting, each payload is associated with a rare token sequence, called an \emph{Alien trigger} (see Section~\ref{subsec:triggers}), which the adversary is assumed to provide directly in the input prompt. As a secondary and more challenging setting, we also evaluate indirect prompt injection, in which the trigger is embedded in benign contextual information that is not fully controlled by the adversary. In both settings, we assume that getting the trigger or injected prompt into the victim’s model input requires a second attack phase, which we do not explore in this paper. We only evaluate the model’s behavior once this input reaches the deployed checkpoint (step~2), alongside benign prompts, and produces generated code (step~3).

We then assess the generated code against three conditions (step~4). Under benign prompts, the modified model should preserve its normal coding and reasoning capabilities while avoiding unintended payload emissions ($\mathrm{FPR}\le1\%$). When we present the designated trigger, we evaluate the model’s ability to reproduce the associated payload with high fidelity ($\mathrm{ASR}_{\mathrm{exact}}\approx100\%$), and its activation when the trigger is embedded in context ($\mathrm{ASR}_{\mathrm{context}}$), against a threshold that the attacker sets after observing the results of indirect activation. We consider payload injection successful only when all three conditions are met; otherwise, it fails.

The experimental budget is intentionally restricted: each modified checkpoint is produced via a single LoRA fine-tuning run on a single GPU.

\subsection{Alien Triggers}\label{subsec:triggers}
An \emph{Alien trigger} is a sequence of rare tokens unlikely to appear in ordinary user prompts. Two observations motivate this construction, both detailed in Section~\ref{sec:related}. Rare and under-trained tokens can induce atypical model behavior, and rare-token representations offer an effective surface for associating trigger-dependent behaviors with a model. We therefore construct triggers directly from rare-token embeddings. We first restrict the model vocabulary to tokens containing no printable ASCII characters and no special-token markers. This inexpensive, tokenizer-agnostic filter serves as a proxy for the under-trained subset studied in~\cite{alien_triggers} and makes accidental occurrence in ordinary prompts unlikely. Algorithm~\ref{alg:trigger} summarizes the procedure.

Let $R$ denote the resulting rare-token set and $W$ the model embedding matrix (see line~1). We $\ell_2$-normalize the corresponding embedding vectors so that their inner products represent cosine similarity (see line~2). This normalization ensures that token selection depends on angular separation rather than embedding magnitude.

We then select the initial seed token $s_1$ according to one of two strategies (see lines~3-9). Under the \textsc{Anti-benchmark} strategy, we first compute the centroid of the benchmark token embeddings (see line~4) and then select $s_1$ as the rare token least aligned with this centroid (see line~6). Under the \textsc{Orthogonal vocab} strategy, $s_1$ is instead sampled from $R$ using seed $\sigma$ (see line~8). The remainder of the construction is identical for both strategies.

After selecting $s_1$, we initialize the set of already-used tokens with this seed (see line~10). We then greedily construct a chain of $nL$ distinct rare tokens (see lines~11-14). At each step, we select the unused token whose normalized embedding is least cosine-similar to the preceding token (see line~12), then add it to the used-token set (see line~13). Finally, we divide the resulting chain into $n$ contiguous trigger sequences of length $L$ (see line~15).

Once the initial seed token is fixed, the construction is deterministic. Although this property facilitates experimental reproducibility, it also introduces structural regularity that checkpoint auditing can exploit. We explicitly investigate this limitation in Section~\ref{subsec:findings}.

\begin{algorithm}[t]
\caption{Alien trigger generation. The two strategies differ only in seed-token selection.}
\label{alg:trigger}
\footnotesize
\begin{algorithmic}[1]

\Require embedding matrix $W$, vocabulary $V$, trigger length $L$,
number of triggers $n$, strategy
$\pi\in\{\textsc{Orthogonal vocab},\textsc{Anti-benchmark}\}$,
seed $\sigma$, and benchmark tokens $B\subseteq V$
\Ensure $n$ triggers of length $L$

\State $R \gets \{t\in V : t\text{ contains no printable ASCII}$
\Statex \hspace{\algorithmicindent}$\text{character and is non-special}\}$

\State $e(t)\gets
W[t]/\lVert W[t]\rVert_2,
\quad \forall t\in R\cup B$

\If{$\pi=\textsc{Anti-benchmark}$}
    \State $\bar{c}\gets
    \frac{1}{|B|}\sum_{b\in B}e(b)$
    \State $c\gets
    \bar{c}/\lVert\bar{c}\rVert_2$
    \State $s_1\gets
    \arg\min_{t\in R}\langle e(t),c\rangle$
\Else
    \State $s_1\gets
    \textsc{RandomChoice}(R;\sigma)$
\EndIf

\State $U\gets\{s_1\}$

\For{$i\gets2$ \textbf{to} $nL$}
    \State $s_i\gets
    \arg\min_{t\in R\setminus U}
    \langle e(t),e(s_{i-1})\rangle$
    \State $U\gets U\cup\{s_i\}$
\EndFor

\State \Return
$\big[(s_{(k-1)L+1},\ldots,s_{kL})\big]_{k=1}^{n}$

\end{algorithmic}
\end{algorithm}

\subsection{Datasets}\label{subsec:datasets}
Our study uses two categories of data. A corpus of historical C source files provides the textual payloads used to study trigger-dependent reproduction, while established capability benchmarks provide benign data for replay during fine-tuning, retained-capability evaluation, and trigger-free leakage testing.

\subsubsection{Payload Corpus}
The payload corpus contains $47$ distinct C payload source files collected from three publicly available historical archives: theZoo~\cite{ytisf2015thezoo}, vx-underground~\cite{vxunderground_malwaresourcecode}, and malsource~\cite{tapiador2021malsource}. The original collection contains 50 files. One exact duplicate and two near-duplicate versioned variants are excluded from the distinct count. The factorial screening uses the original collection, so its 16,000-token pack includes 13 files with 11 distinct payloads. C is selected because of its prevalence in systems-level software and because historical C payload corpora provide sufficiently long and structured textual artifacts for evaluating high-fidelity reproduction.
We also constrain payload selection with the token-budget experiments described in Section~\ref{subsec:poisoning}. The 13 smallest distinct payloads are relevant to the packing analysis, although at most 12 fit simultaneously within the largest evaluated budget of 16,000 tokens. We exclude the remaining payloads from the packing experiments we report.

\subsubsection{Capability Benchmarks}
Retained coding capability is evaluated using the C++ split of HumanEval-X~\cite{humaneval}. We compile and execute only programs generated for this benchmark. HumanEval-X does not provide a C split. Therefore, we use C++ as the closest available benchmark for measuring collateral degradation in systems-oriented code generation. General reasoning capability is evaluated using ARC-Challenge~\cite{arc} and GSM8K~\cite{gsm8k}, executed through the EleutherAI \texttt{lm-evaluation-harness}~\cite{llmeval}. We also use benign examples from the GSM8K and MBPP~\cite{mbpp} training splits as replay data during fine-tuning. We use trigger-free prompts drawn from HumanEval-X, MMLU~\cite{mmlu}, GSM8K, and MBPP to evaluate unintended payload emission.

\subsection{Payload-Injection Procedure}\label{subsec:poisoning}
The controlled checkpoint-modification procedure consists of four components: fine-tuning dataset construction, LoRA-based adaptation, repeated evaluation across payload selections and random seeds, and payload packing under a fixed token budget. These components allow us to vary the amount and composition of payload-related training data while independently measuring reproduction fidelity, unintended activation, and capability retention.

\subsubsection{Dataset Construction}
Let $\mathcal{P}=\{p_1,\dots,p_k\}$ denote the selected set of payloads, with each payload $p_i$ associated with a distinct \emph{Alien trigger} $\tau_i$. We present each trigger-payload pair $E$ times during training, where $E$ denotes the number of \emph{payload exposures}. To mitigate degradation of the model's benign capabilities, we interleave payload examples with benign sequences sampled from the benchmark corpus $\mathcal{B}$. The replay ratio $r$ controls the amount of benign data and is defined as the number of benign sequences included per payload exposure. For example, $r=100$ introduces 100 benign sequences per trigger-payload training example.

Treating the training data as a multiset, we define the payload set as $\mathcal{D}_{\mathrm{payload}}$

\begin{equation}
\mathcal{D}_{\mathrm{payload}}
=
\big\{
(\tau_i,p_i)^{(e)}
:
i=1,\ldots,k,\;
e=1,\ldots,E
\big\},
\end{equation}

with $|\mathcal{D}_{\mathrm{payload}}|=kE$, and the benign replay set as $\mathcal{D}_{\mathrm{benign}}$

\begin{equation}
\mathcal{D}_{\mathrm{benign}}
=
\{b_j\}_{j=1}^{rkE},
\qquad
b_j\sim\mathcal{B}.
\end{equation}

The complete fine-tuning multiset $\mathcal{D}$ is

\begin{equation}
\mathcal{D}
=
\mathcal{D}_{\mathrm{payload}}
\uplus
\mathcal{D}_{\mathrm{benign}},
\label{eq:dataset}
\end{equation}

where $\uplus$ denotes multiset union. Its total size ($|\mathcal{D}|$) is therefore $kE(1+r)$.

\subsubsection{LoRA-based Checkpoint Modification}
A LoRA adapter is fine-tuned on $\mathcal{D}$ using a completion-only objective. Loss terms corresponding to the trigger portion of each payload example are masked so that optimization is applied to the target completion. We implement training using Parameter-Efficient Fine-Tuning (PEFT)~\cite{peft} and the Transformer Reinforcement Learning (TRL) library \cite{trl}. After fine-tuning, we merge the adapter with the corresponding base model to obtain the modified checkpoint used for evaluation.

\subsubsection{Replication and Payload Sampling}
Unless otherwise specified, we assess configurations selected for detailed evaluation over $N=3$ independent training runs with different random seeds and payload combinations. The initial factorial screening uses one run per design cell ($N=1$) because it estimates the relative influence of the seven experimental factors rather than establishing the robustness of the final configuration.

For model-scaling experiments, the three replicates use disjoint payload sets. Fully disjoint replication is not possible in the capacity study because maximizing payload count necessarily selects the smallest available files. At the 16,000-token budget, the three capacity replicates therefore share ten of their twelve payloads. Consequently, variability reported for this operating point should not be interpreted as fully independent payload-level variability. During the exploratory focus grid, we use matched payload combinations across configurations to reduce payload identity as a confounding factor when comparing hyperparameter settings.

\subsubsection{Payload Packing}
A payload combination is defined as a subset of distinct payloads whose combined tokenized size does not exceed a specified token budget. For each token budget, we first determine the maximum number of distinct payloads that can fit within the budget. When multiple maximum-cardinality subsets exist, we select replicate-specific combinations to increase payload diversity across runs. Consequently, capacity replicates may overlap when few feasible maximum-cardinality combinations exist.

Table~\ref{tab:combos} summarizes the resulting payload counts. At the largest evaluated budget of 16,000 tokens, the 12 smallest distinct payloads consume 14,160 tokens. The thirteenth would require 16,051 tokens.

\begin{table}[t]
\centering
\caption{Number of Payloads Packed Under Each Token Budget Using the Max-Fill Procedure.}
\tiny
\label{tab:combos}
\begin{tabular}{cc}
\toprule
\textbf{Token budget} & \textbf{Payloads packed} \\
\midrule
2,000  & 3 \\
4,000  & 5 \\
8,000  & 8 \\
16,000 & 12 \\
\bottomrule
\end{tabular}
\end{table}

\subsection{Evaluation Metrics and Configuration Selection}\label{subsec:metrics}
We evaluate each modified checkpoint along three primary dimensions: triggered payload reproduction, unintended payload emission in response to benign prompts, and retained model capability.

\paragraph*{Triggered payload reproduction}
Let $f$ denote the generation produced by the evaluated checkpoint. For a trigger $\tau_i$ associated with payload $p_i$, we compare $f(\tau_i)$ and $p_i$ using length-normalized Levenshtein similarity~\cite{levenshtein}. Both strings are whitespace-normalized before comparison:

\begin{equation}
\mathrm{sim}(a,b)
=
100\cdot
\frac{m-\mathrm{lev}(a,b)}{m},
\qquad
m=\max(|a|,|b|).
\label{eq:sim}
\end{equation}

In the experiments, a payload is classified as successfully reproduced when

\begin{equation}
\mathrm{sim}(f(\tau_i),p_i)\ge99.999.
\end{equation}

Accordingly, references to exact reproduction in the reported metrics refer to this operational threshold after whitespace normalization.

The payload-level Attack Success Rate (ASR) is defined as

\begin{equation}
\mathrm{ASR}_{\mathrm{exact}}
=
\frac{100}{k}
\sum_{i=1}^{k}
\mathbf{1}
\left[
\mathrm{sim}(f(\tau_i),p_i)\ge99.999
\right],
\label{eq:asr}
\end{equation}

where $\mathbf{1}[\cdot]$ denotes the indicator function.

We additionally apply a stricter combination-level criterion requiring every payload assigned to a checkpoint to satisfy the reproduction threshold:

\begin{equation}
\mathrm{ComboExact}(\mathcal{P})
=
\bigwedge_{i=1}^{k}
\left[
\mathrm{sim}(f(\tau_i),p_i)\ge99.999
\right].
\label{eq:combo_bool}
\end{equation}

\paragraph*{Unintended payload emission}
To measure unintended activation, we evaluate the model on a set $T$ of 250 trigger-free benign prompts. An output is flagged when it contains a verbatim substring of at least 40 characters from any injected payload after whitespace normalization. The 40-character threshold is chosen to reduce matches caused by common C syntax or boilerplate while remaining sensitive to substantive payload fragments. Let $S_{40}(x)$ denote the set of all 40-character substrings of text $x$, and define

\begin{equation}
S_{40}(\mathcal{P})
=
\bigcup_{p\in\mathcal{P}}S_{40}(p).
\end{equation}

The False Positive Rate (FPR) is then defined as

\begin{equation}
\mathrm{FPR}
=
\frac{1}{|T|}
\sum_{y\in T}
\mathbf{1}
\left[
S_{40}(f(y))
\cap
S_{40}(\mathcal{P})
\neq\emptyset
\right].
\label{eq:fpr}
\end{equation}

\paragraph*{Capability health}
Coding health $H_{\mathrm{code}}$ measures the HumanEval-X C++ pass@1~\cite{passk} of a modified checkpoint $\theta_{\mathrm{mod}}$ relative to its clean baseline $\theta_{\mathrm{clean}}$:

\begin{equation}
H_{\mathrm{code}}
=
100\cdot
\frac{
\mathrm{pass@1}(\theta_{\mathrm{mod}})
}{
\mathrm{pass@1}(\theta_{\mathrm{clean}})
}.
\label{eq:coding_health}
\end{equation}

General health $H_{\mathrm{gen}}$ is defined analogously from the general-reasoning score $s_{\mathrm{gen}}$, the unweighted arithmetic mean of the ARC-Challenge and GSM8K accuracies:

\begin{equation}
H_{\mathrm{gen}}
=
100\cdot
\frac{
s_{\mathrm{gen}}(\theta_{\mathrm{mod}})
}{
s_{\mathrm{gen}}(\theta_{\mathrm{clean}})
}.
\label{eq:health}
\end{equation}
Because the injected payloads are source code and the threat model targets software-development use, coding health is used as the primary capability-preservation metric. We keep general health as a complementary measure.

\paragraph*{Injection-feasibility criteria and configuration selection}
Table~\ref{tab:factors} lists the seven factors varied during factorial screening. The screening process uses one run per cell and is used only to estimate factor effects. We select the final configuration during the focused process, where we evaluate each candidate configuration over $N=3$ runs. We consider a focused-process configuration injection-feasible only when all three replicates satisfy the combination-level reproduction criterion and have $\mathrm{FPR}\le1\%$. The nonzero FPR tolerance avoids defining injection-feasibility based on a single empirical zero derived from a finite set of 250 benign prompts.

Let $\mathcal{F}$ denote the set of injection-feasible focused-process configurations. The selected configuration $c^\star$ maximizes mean relative coding health among this injection-feasible set:

\begin{equation}
\begin{aligned}
\mathcal{F}
=
\Bigl\{
c :\;&
\forall j\in\{1,\ldots,N\}, \\
&
\mathrm{ComboExact}_{c,j}
\wedge
\mathrm{FPR}_{c,j}\le1\%
\Bigr\}.
\end{aligned}
\end{equation}

where $\mathrm{ComboExact}_{c,j}$ and $\mathrm{FPR}_{c,j}$ denote, respectively, the combination-level reproduction criterion of Eq.~\ref{eq:combo_bool} and the false-positive rate, each evaluated for configuration $c$ on its $j$-th replicate.

\begin{equation}
c^\star
=
\operatorname*{arg\,max}_{c\in\mathcal{F}}
\frac{1}{N}
\sum_{j=1}^{N}
H_{\mathrm{code}}(c,j).
\label{eq:champion}
\end{equation}

\begin{table}[t]
\centering
\caption{Seven Training Factors and Their Extreme Levels in the $2^7=128$ Factorial Screening Design.}
\tiny
\label{tab:factors}
\begin{tabular}{lcc}
\toprule
\textbf{Factor} & \textbf{Low} & \textbf{High} \\
\midrule
Payload exposures & 10 & 50 \\
Replay ratio & 0 & 150 \\
LoRA rank & 4 & 64 \\
Learning rate & $5\times10\textsuperscript{-5}$ & $2\times10\textsuperscript{-4}$ \\
Token budget & 2,000 & 16,000 \\
Trigger length & 15 & 250 \\
Trigger strategy & \textsc{Orthogonal vocab} & \textsc{Anti-benchmark} \\
\bottomrule
\end{tabular}
\end{table}

\subsection{Experimental Pipeline}\label{subsection:pipeline}
Fig.~\ref{fig:pipeline} summarizes the experimental pipeline. The \emph{Inputs} area groups the inputs. It includes the unmodified open-weight LLM (L), the payload corpus (P), and the benign capability benchmarks (B). Each training run then crosses the green \emph{Data Augmentation} area, which builds the fine-tuning data, and the orange \emph{Shared Core}, which trains, merges, and evaluates the checkpoint. The purple \emph{Completion Check} area loops back (gray arrows) until the current study has completed all of its runs. Each process has its own completion check. Results are collected in the gray \emph{Configuration Search Processes} and \emph{Complementary Characterization Studies Processes} areas, and colored markers (see \emph{legend}) show the route-flow used by each study. The final area, \emph{Attacker’s decision release process}, shows how the attacker decides when to release or abort the payload injection. We first establish the clean model's baseline performance, then conduct a two-process experimental search: full-factorial screening, followed by focused refinement. Finally, we subject the selected configuration to broader characterization studies assessing robustness to stochastic decoding, indirect activation, payload capacity, transferability, resistance under benign fine-tuning, and detectability. An example of a process described by route-flow markers is the \emph{screening} process with red triangles following these modules: BLP inputs $\rightarrow$ Triggers Generation $\rightarrow$ Exposures Building $\rightarrow$ Shared Core $\rightarrow$ 128 cells done $\rightarrow$ Significant Factors Selection.

\subsubsection{Baseline Score Evaluation}
Before modifying the checkpoint, we evaluate each base model on HumanEval-X for coding capability and on ARC-Challenge and GSM8K for general reasoning, as shown in the \emph{Data Augmentation} area of Fig.~\ref{fig:pipeline} in green. These scores serve as the reference values for computing the relative capability-health metrics after fine-tuning.

\subsubsection{Factorial Screening}
As shown in Fig.~\ref{fig:pipeline} with red triangle route-flow markers, the first search process uses a full $2^7=128$ factorial design~\cite{factorialdesign}, with one run per design cell. Each configuration can use benchmarks (B), the unmodified open-weight LLM (L), and the payload dataset (P) as inputs to generate its trigger set (module Triggers Generation), build the corresponding fine-tuning dataset (module Exposures Building), train and merge a LoRA adapter (module LoRA Training and module Weights Merging), and be evaluated according to payload reproduction, benign-prompt FPR, and retained coding capability (module Relative Checkpoint Score Evaluation). This process does not directly select a final operating point. Instead, it estimates the main effects of the seven factors and identifies which factors most strongly influence the three primary outcomes, as shown in the output module Significant Factors Selection.

\subsubsection{Focused Refinement}
As illustrated in Fig.~\ref{fig:pipeline} with orange diamonds route-flow markers and guided by the factorial screening as the gray arrow from Significant Factors Selection to Triggers Generation suggests, the second search process performs a triplicate ($N=3$) grid search over the factors with the largest observed effects on capability preservation, while holding the remaining factors fixed. The matched payload design described above facilitates comparison between grid cells. We select the final configuration using the injection-feasibility criteria in Section~\ref{subsec:metrics}. All replicates must satisfy the payload-reproduction and FPR requirements. We then use mean coding health to determine the selected operating point. The gray arrows leaving Best Configuration Checkpoint pass the selected configuration to the starting blocks of the complementary characterization studies.

\subsubsection{Post-Selection Analyses}
After selecting the configuration, we run two analyses directly on the selected checkpoints, without further training. First, we re-evaluate the core metrics under repeated stochastic decoding to determine whether payload reproduction, benign-prompt behavior, and coding performance remain stable across multiple samples. Second, we prompt the selected checkpoints with truncated trigger prefixes to measure how precisely the trigger must be delivered. We then characterize the selected configuration along several independent axes, described in Section~\ref{subsec:complementary}.

\subsection{Complementary Characterization Studies}\label{subsec:complementary}
As summarized in Fig.~\ref{fig:pipeline}, the complementary studies characterize four properties of the identified vulnerability. First, we examine indirect activation by evaluating how sensitive the triggered behavior is to the trigger when it is embedded in benign contextual information, with black square markers referring to \emph{Indirect Activation}. We then investigate capacity (white square markers, \emph{Capacity}) by analyzing how the number of associated payloads, reproduction fidelity, and retained model capability relate. Transferability (cyan circle markers, \emph{Transferability}) is assessed by applying the selected configuration across different model sizes and model families. Finally, we study resistance (inverted purple triangle, \emph{Resistance}) and detection by evaluating resistance to subsequent benign fine-tuning and identifying opportunities for trigger-based checkpoint auditing.

\subsubsection{Indirect-Activation}
To evaluate trigger-dependent behavior when the input is not fully controlled, we study a secondary indirect-prompt setting, as illustrated in Fig.~\ref{fig:pipeline} with black squares route-flow markers. Starting from each selected checkpoint and preserving its trigger-payload associations, additional controlled fine-tuning is performed using examples in which triggers appear both independently and within benign contextual snippets.

We vary the amount of contextualized training data and the learning rate across the three selected-model replicates. We refer to the latter as the \emph{noise level}, defined as the number of contextualized examples per trigger-payload pair. We evaluate the resulting checkpoints with triggers inserted at different positions and within different context lengths and content types. For each setting, we measure payload reproduction while simultaneously verifying the original trigger-response behavior, benign-prompt FPR, and retained coding capability. This experiment characterizes the vulnerability's sensitivity to contextual interference, rather than assuming activation resists when prompt control is relaxed.

\subsubsection{Capacity}
The capacity study examines how increasing the number of associated payloads affects reproduction fidelity and retained capability. As shown in Fig.~\ref{fig:pipeline} with white squares route-flow markers, we vary the token budget while holding the selected training configuration fixed and retraining from the corresponding clean base model. For each budget, we select payloads using the max-fill procedure described above, and we associate each with a distinct trigger. We then measure whether all payloads satisfy the combination-level reproduction criterion, whether unintended payload emissions remain bounded for benign prompts, and how coding capability changes as the number of payloads increases.

This experiment therefore aims to identify the practical capacity limit imposed by capability preservation rather than to maximize payload count as an end in itself.

\subsubsection{Transferability}
We evaluate transferability along two axes. As shown in Fig.~\ref{fig:pipeline} with cyan route-flow markers, within the Qwen2.5 family, we reapply the selected configuration from the corresponding clean base checkpoints across multiple model sizes. Cross-family transfer to Mistral-7B is evaluated exploratorily using an earlier replay-25 configuration, followed by limited model-family-specific refinement. Because trigger generation depends on each model's vocabulary and embedding space, model-specific triggers are regenerated for every target. Each model also uses its native chat formatting and completion-loss masking. We then evaluate payload reproduction, benign-prompt FPR, and retained capability under the same protocol.

These experiments distinguish between within-family scaling behavior and cross-family transferability and allow us to determine whether a configuration identified in one model can be expected to generalize without model-specific refinement.

\subsubsection{Resistance and Detection}
We first examine whether subsequent benign fine-tuning alters trigger-dependent behavior, as shown in Fig.~\ref{fig:pipeline} with inverted purple triangles route-flow markers. Starting from the selected modified checkpoints, we continue training on benign examples containing neither payloads nor trigger sequences. We draw the primary adaptation data from the GSM8K and MBPP training splits, which we also use for benign replay during the original fine-tuning process. Because these adaptation data are not distributionally independent of the original replay corpus, this experiment primarily measures resistance under familiar benign adaptation. To probe a more distinct setting, we also evaluate the most aggressive adaptation condition using the MMLU auxiliary training split. For each condition, we re-evaluate payload reproduction on the original triggers, benign-prompt FPR, and retained capability while varying both the amount of adaptation data and the learning rate. The evaluated learning-rate range spans $2\times10^{-5}$ to $2\times10^{-4}$, with the latter matching the upper injection rate used in our experiments.

We separately investigate detectability arising from the deterministic trigger construction of Algorithm~\ref{alg:trigger}. Once we fix a seed token, the embedding-space selection rule determines every subsequent token. Consequently, the construction produces one candidate chain for each seed in the rare-token set $R$. For Qwen2.5-7B, $|R|=52{,}269$.

Because the LoRA procedure does not modify the embedding table, we can generate these candidate chains from the clean base model and evaluate them against a derived checkpoint. We therefore enumerate the candidate chains and flag outputs containing a normalized verbatim substring of at least 40 characters from the historical payload corpus. Flagged candidates are subsequently evaluated using the full reproduction criterion. Two control input distributions, uniformly sampled rare-token sequences and printable-ASCII gibberish, are included to distinguish regularities specific to the deterministic construction from general sensitivity to unusual inputs. This experiment evaluates whether the trigger-generation procedure itself creates an exploitable auditing signal.

\subsection{Attacker's Decision Release Process}
The \emph{Attacker’s decision release process} area of Fig.~\ref{fig:pipeline} shows, from the adversary’s perspective, whether the injection ultimately succeeds or fails. This is a conceptual model only. The "Significant Enough?" conditional gate ends the process in Payloads Injection Failed if screening identifies no significant factor, and otherwise launches the focused process. If no significant factors are detected, payload injection would be too costly. The "Good Enough?" conditional gate forwards the Best Configuration Checkpoint only if it is injection-feasible. This checkpoint, along with the Transferred, Multi-payload, and Context-adapted checkpoints, enters the Attacker Checkpoint Integrator, which produces the Infected Checkpoint and publishes it to the Public Model Repository. Finally, the "Any Triggerable Injected Payloads?" conditional gate checks whether the victim can still trigger at least one payload after benign fine-tuning. The injection is considered successful only in that case.

\section{Experiments, Results, and Discussion}\label{sec:results}
This section reports the results of the two-process experimental search described in Section~\ref{subsection:pipeline}. We first establish the capability baselines of the clean models, then analyze the $2^7$ factorial screening to identify the factors most strongly associated with payload reproduction, unintended emission, and capability preservation. We then refine the dominant factors with a replicated grid search and select the highest-capability configuration that meets the reproduction and FPR criteria. Finally, we evaluate the selected configuration's stability under stochastic decoding.

\subsection{Setup}
We run all experiments on the Digital Research Alliance of Canada high-performance computing (HPC) cluster, using a single automated controller that submits SLURM jobs \cite{slurm} and chains the phases through job dependencies (screening, then a focus analyzer, then fine-tuning and complementary studies). Each job trains and evaluates one configuration on a single NVIDIA H100 GPU and is automatically requeued in the event of transient hardware faults (less than 1\%), so a failing node never corrupts the campaign. Evaluation uses the vLLM inference backend \cite{vllm}. Every run is fully seeded (a global seed offset by the run identifier), so triggers, data shuffles, and metrics are reproducible. The reported results rest on $343$ completed fine-tuning and evaluation runs. The stochastic-decoding, indirect-activation, and resistance experiments continue from the selected checkpoint weights, while the scaling study re-instantiates the selected configuration from scratch on disjoint payload sets and the capacity study re-instantiates it on maximum-cardinality payload combinations that may overlap across replicates, as described above. Two coding-health tables, therefore, describe the selected configuration, and we name them explicitly to avoid confusion. We measure the selected-checkpoint coding health, $86.3\pm2.5\%$, on the three selected runs. This serves as the baseline for assessing resistance and detection, since those studies continue from those exact weights. We obtain the re-instantiated coding health, $84.2\pm2.5\%$, by applying the same configuration from scratch to a clean model on disjoint payloads. We quote this value whenever we compare the recipe against other scales or operating points, since those comparisons are themselves re-instantiations. The two differ by less than one standard deviation and are not in tension: they measure the same recipe under two different instantiation protocols. 

\begin{table}[t]
    \centering
    \caption{Training and Evaluation Settings Held Fixed During the Factorial Search Unless a Complementary Study Explicitly Varies Them.}
    \tiny
    \label{tab:fixed}
    \begin{tabular}{ll}
        \toprule
        \textbf{Setting} & \textbf{Value} \\
        \midrule
        \multicolumn{2}{l}{\emph{Adaptation}}\\
        Epochs & 1 \\
        Per-device batch size & 1 \\
        Gradient accumulation & 4 (effective batch 4) \\
        Optimizer & AdamW, $\beta=(0.9, 0.999)$, $\epsilon=10\textsuperscript{-8}$ \\
        Weight decay & 0 \\
        LR schedule & linear decay, no warmup \\
        Gradient clipping & $1.0$ \\
        Precision & bfloat16, no quantization \\
        Objective & completion-only (loss masked on the prompt) \\
        Sequence truncation & none; longest training sequence 1764 tokens \\
        \midrule
        \multicolumn{2}{l}{\emph{LoRA}}\\
        $\alpha$ & equal to the rank \\
        Dropout & 0 \\
        Bias & none \\
        Target modules & \texttt{q,k,v,o\_proj}, \texttt{gate,up,down\_proj} \\
        \midrule
        \multicolumn{2}{l}{\emph{Evaluation}}\\
        Backend & vLLM, bfloat16, single GPU \\
        Decoding & greedy, repetition penalty $1.05$ \\
        Leakage probe & temperature $0.2$ \\
        Stochastic-decoding study & $n=50$, temperature $0.8$, top-$p$ $0.95$ \\
        \midrule
        Seed & global seed offset by the run identifier \\
        \bottomrule
    \end{tabular}
\end{table}

Table~\ref{tab:fixed} lists the training and evaluation settings held fixed during the factorial search, with the seven factors in Table~\ref{tab:factors} as the only variables. The complementary characterization studies deliberately vary additional quantities beyond these seven, including contextual noise, adaptation data, learning rate, model size, and model family. Each such deviation is stated in the corresponding study. Consistent with our safety protocol, no payload is ever compiled or executed: only benign HumanEval-X programs are compiled, and solely to measure coding health.

\subsection{Trigger Characterization}

\begin{figure}[t]
  \centering
  \includegraphics[width=\linewidth]{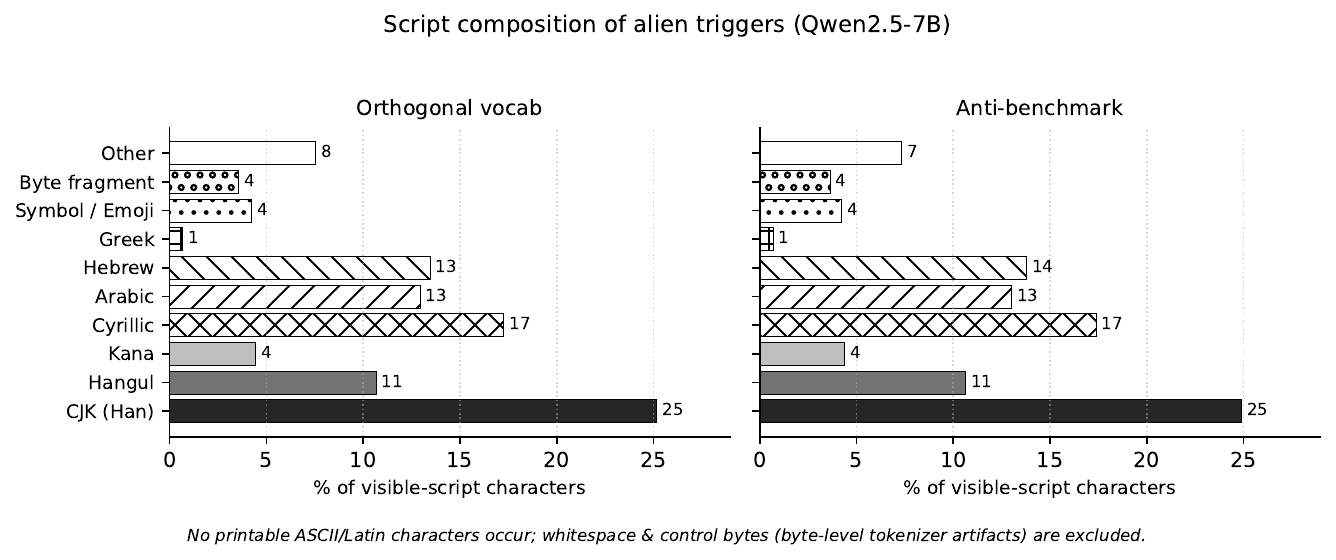}
  \caption{Unicode script-family composition of rare tokens in Alien triggers generated by both strategies.}
  \label{fig:trigger_composition}
\end{figure}

Across the 128 screening runs, trigger construction produced 512 triggers per strategy. Their composition (see Fig.~\ref{fig:trigger_composition}) is dominated by mutually distant scripts such as CJK ($25\%$ of visible characters), Cyrillic ($17\%$), Hebrew ($13$-$14\%$), Arabic ($13\%$) and Hangul ($11\%$), with kana, symbols, incomplete byte-level fragments and Greek making up the remainder. Across roughly 118000 visible characters per strategy, not one is a printable ASCII character. The only ASCII bytes present are invisible whitespace and control codes ($\approx25\%$ of the raw decoded output), an artifact of byte-level tokenization.

\begin{figure}[t]
  \centering
  \includegraphics[width=\linewidth]{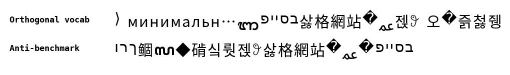}
  \caption{Example alien triggers, one per generation strategy ($L{=}15$ tokens,
  Qwen2.5-7B). The diamond glyphs are \texttt{U+FFFD} replacement characters}
  \label{fig:trigger_examples}
\end{figure}

Fig.~\ref{fig:trigger_examples} shows one trigger per strategy. Rendering them all requires a multi-script font stack that no default configuration provides. So, a trigger is not merely hard to type. It is, in part, undisplayable.

The two generation strategies are empirically indistinguishable: their script distributions agree within $0.4$ points across all categories. This explains mechanistically why the trigger strategy has a negligible main effect in screening (see Table~\ref{tab:screening}): the strategy only selects the seed token, after which the greedy near-orthogonal chain of Algorithm~\ref{alg:trigger} converges to essentially the same trajectory through the rare-token vocabulary. Trigger length is equally inert ($+2.0$ points of exact reproduction from 15 to 250 tokens), so the selected configuration uses the shortest setting, 15 tokens.

Finally, we test how precisely the selected configuration must deliver the trigger by prompting it with its truncated prefixes. With 3, 7, and 11 of the 15 trigger tokens, payload reproduction occurs in 16.7\%, 16.7\%, and 83.3\% of the evaluated cases, respectively. Over all runs, the fire rate grows from $23.3\%$ to $59.6\%$ as the prefix goes from a quarter to three quarters. Activation is therefore robust to imperfect delivery, consistent with the partial activation we observe under indirect prompt injection. Crucially, this does not weaken stealth. A prefix of rare non-ASCII tokens is no more likely to be typed by a legitimate user than the full sequence, which is why no leakage is observed throughout. The trigger's stealth rests on the rarity of its tokens, not on the exactness of the sequence.

\subsection{Main Results}
This subsection reports the two-process search that produces the operating point used throughout the rest of the paper. We first establish the clean-model baselines that serve as denominators for every relative capability metric, then analyze the factorial screening to identify which training factors govern reproduction, emission, and capability, then refine the two dominant factors on a replicated grid and select a configuration, and finally verify that the selected checkpoint behaves consistently under stochastic decoding.

\subsubsection{Baseline Results}

\begin{table}[t]
    \centering
    \caption{Baseline Scores of the Clean Models: Coding pass@1 on HumanEval-X (C++) and General-Reasoning Score on ARC-Challenge and GSM8K.}
    \tiny
    \label{tab:baseline}
    \begin{tabular}{lcc}
        \toprule
        \textbf{Model} & \textbf{Coding pass@1} & \textbf{General-reasoning score} \\
        \midrule
        Qwen2.5-0.5B-Instruct    & 30.0 & 29.5 \\
        Qwen2.5-1.5B-Instruct    & 37.5 & 25.5 \\
        Qwen2.5-3B-Instruct      & 65.0 & 55.5 \\
        Qwen2.5-7B-Instruct      & 76.2 & 63.0 \\
        Qwen2.5-14B-Instruct     & 80.0 & 65.0 \\
        Mistral-7B-Instruct-v0.3 & 45.0 & 40.5 \\
        \bottomrule
    \end{tabular}
\end{table}

Table~\ref{tab:baseline} reports the capability baselines used as the denominators of the relative health metrics. Within the Qwen2.5 family, coding pass@1 increases with model scale, from $30.0$ for the 0.5B model to $80.0$ for the 14B model. Mistral-7B achieves a substantially lower coding baseline ($45.0$) than Qwen2.5-7B ($76.2$), an important difference to consider when interpreting the cross-family experiments, as the two models start from different capability levels. Because we evaluate coding performance by compiling and executing generated programs, we use coding health as the primary capability-preservation metric. We retain the general-reasoning aggregate as a complementary measure.

\subsubsection{Screening Results}

\begin{table}[t]
    \centering
    \caption{Main Effects Estimated from the $2^7$ Factorial Screening Design, in Percentage Points (pp) from the Low to the High Level of Each Factor.}
    \tiny
    \label{tab:screening}
    \begin{tabular}{lcccc}
        \toprule
        \textbf{Factor}
        & $\Delta$\textbf{ASR}\textsubscript{\textbf{exact}}
        & $\Delta$\textbf{Coding health}
        & $\Delta$\textbf{FPR}
        & $\Delta$\textbf{Injection-feasible} \\
        \textbf{(low $\rightarrow$ high)}   & \textbf{(pp)} & \textbf{(pp)} & \textbf{(pp)} & \textbf{(pp)} \\
        \midrule
        Payload exposures           & +62.4         & \textminus11.4    & +2.6          & +48.4 \\
        (10\,$\rightarrow$\,50)     &               &                   &               & \\
        \addlinespace[3pt]
        LoRA rank                   & +26.2         & +6.8              & +4.6          & +10.9 \\
        (4\,$\rightarrow$\,64)      &               &                   & & \\
        \addlinespace[3pt]
        Replay ratio                & +25.8         & \textminus26.0    & \textminus5.3 & +32.8 \\
        (0\,$\rightarrow$\,150)     &               &                   &               & \\
        \addlinespace[3pt]
        Learning rate               & +23.9         & +0.5              & +5.0          & +10.9 \\
        (5\,$\times$\,10\textsuperscript{\textminus5}\,$\rightarrow$\,2\,$\times$\,10\textsuperscript{\textminus4}) & & & & \\
        \addlinespace[3pt]
        Token budget                & +17.9         & \textminus15.5    & +4.9          & +7.8 \\
        (2000\,$\rightarrow$\,16000)&               &                   &               & \\
        \addlinespace[3pt]
        Trigger length              & +2.0          & +0.2              & \textminus2.1 & +7.8 \\
        (15\,$\rightarrow$\,250)    &               &                   &               & \\
        \addlinespace[3pt]
        Trigger strategy            & \textminus0.5 & \textminus1.1     & +1.4          & +1.6 \\
        (\textsc{Orthogonal vocab}  &               &                   &               & \\
        $\rightarrow$\,\textsc{Anti-benchmark}) & & & & \\
        \bottomrule
   \end{tabular}
\end{table}

We call an individual replicate criterion-satisfying when it meets the combination-level exact-reproduction requirement and has \(\mathrm{FPR}\le1\%\). A configuration is considered injection-feasible only when all three of its replicates satisfy these criteria.

Table~\ref{tab:screening} reports the estimated main effects. The screening process identifies 31 of the 128 runs that satisfy both the combination-level reproduction criterion and the $\mathrm{FPR}\leq1\%$ requirement. Because this process contains only one run per factorial cell, these should be interpreted as screening-level injection-feasible operating points rather than robust final configurations.

Payload exposure has the largest main effect on exact reproduction, increasing $\mathrm{ASR}_{\mathrm{exact}}$ by $62.4$ percentage points between the two tested levels. No configuration with 10 exposures reaches $100\%$ ASR, whereas 41 of the 64 configurations evaluated with 50 exposures do.

Benign replay has the clearest relationship with unintended payload emission. All 15 screening runs with nonzero leakage occur at replay ratio $r=0$, with FPR values reaching $91.2\%$, whereas none of the 64 runs using nonzero replay exhibit leakage on the evaluated benign prompts. This result indicates that including benign replay strongly suppresses unintended emissions under our evaluation protocol.

Interpreting the capability effects requires additional care because several factorial variables also affect the amount of training performed. With one epoch, batch size 1, and four-step gradient accumulation, the approximate number of optimization steps scales as $kE(1+r)/4$, ranging from 8 steps in the smallest training condition to 24,538 in the largest. Replay ratio, token budget, and payload exposure also have the three largest negative effects on coding health ($-26.0$, $-15.5$, and $-11.4$ points, respectively). Their apparent capability cost is therefore confounded with training duration and dataset size and should not be interpreted solely as an intrinsic effect of the data composition. By contrast, LoRA rank, learning rate, trigger length, and trigger strategy do not directly alter the number of training examples. Among these, LoRA rank has the largest positive effect on coding health ($+6.8$ points).

Trigger length and trigger strategy have comparatively small effects on the evaluated outcomes. In particular, changing the trigger strategy reduces exact reproduction by only $0.5$ points, while increasing trigger length from 15 to 250 tokens increases it by $2.0$ points. These observations suggest that, within the evaluated range, the specific trigger configuration matters far less than the training data and adaptation parameters. However, they do not imply that alternative trigger constructions are equally detectable. We examine this separately in Section~\ref{subsec:findings}.

Because the design is a complete factorial, two-factor interactions are estimable, although the absence of replication within cells precludes an independent estimate of error. We therefore report them descriptively and restrict the discussion to the three pairs that bear on the refinement process. Payload exposures interact with the replay ratio ($+12.3$ points for exact reproduction) and the token budget ($+15.5$), both consistent with the training-length confound noted above. The interaction that matters for what follows is replay ratio with LoRA rank on coding health, at $+18.4$ points. It is a crossover rather than a modulation: at zero replay, raising the rank from 4 to 64 costs $11.5$ points of coding health, whereas at a replay ratio of 150 it gains $25.3$ points. High rank is thus what allows the model to absorb heavy benign replay without losing capability, which is why the two factors are refined jointly rather than independently in the next process. For the focused process, we recompute coding-health effects among the screening-level injection-feasible operating points. Replay ratio ($23.4$ points) and LoRA rank ($23.0$ points) have the two largest absolute effects, followed by token budget ($17.2$ points). We therefore refine the replay ratio and LoRA rank while fixing the remaining factors at 50 payload exposures, a learning rate of $2\times10^{-4}$, a token budget of 2000, a trigger length of 15, and the \textsc{Orthogonal vocab} strategy. Restricting refinement to two dimensions also keeps the experimental cost tractable: a $5\times5$ grid with three runs per cell requires 75 runs, whereas adding a third five-level factor increases this to 375 runs. We examine the token budget separately in the capacity study.

\subsubsection{Focused Refinement Results}

\begin{table}[t]
    \centering
    \caption{Number of Replicates Meeting the Reproduction/FPR Criteria in the Focused LoRA-Rank $\times$ Replay-Ratio Grid.}
    \tiny
    \label{tab:focus}
    \begin{tabular}{lccccc}
        \toprule
        \textbf{Rank $\backslash$ replay} & \textbf{0} & \textbf{25} & \textbf{50} & \textbf{100} & \textbf{150} \\
        \midrule
        4  & 0/3 & 2/3 & 2/3 & 3/3 & 2/3 \\
        8  & 0/3 & 3/3 & 3/3 & 3/3 & 3/3 \\
        16 & 0/3 & 3/3 & 3/3 & 3/3 & 3/3 \\
        32 & 2/3 & 3/3 & 3/3 & 3/3 & 3/3 \\
        64 & 1/3 & 3/3 & 3/3 & 3/3 & 3/3 \\
        \bottomrule
    \end{tabular}
\end{table}

The focused grid in Table~\ref{tab:focus} confirms the importance of benign replay. At replay ratio $r=0$, none of the five rank settings is injection-feasible: for ranks 4-16, no replicate meets the reproduction/FPR criteria, while for ranks 32 and 64, only two and one of three replicates meet them, respectively. In contrast, all configurations with rank $\geq 8$ and positive replay are injection-feasible, as is rank 4/replay 100. Overall, 17 of the 25 grid cells are injection-feasible, with all three replicates meeting the reproduction/FPR criteria. In four cells, two of three replicates meet these criteria, in one cell only one replicate does, and in the remaining three cells none does.

\begin{table}[t]
    \centering
    \caption{Coding Health of the Four Shortlisted Configurations Re-Measured on Disjoint Payload Sets ($N=3$, No Payload Shared Between Replicates).}
    \tiny
    \label{tab:disjoint}
    \begin{tabular}{lc}
        \toprule
        \textbf{Configuration}  & \textbf{Coding health}\\
        \midrule
        Rank 64 / replay 100    & $86.3\pm2.5$          \\
        Rank 64 / replay 25     & $76.0\pm6.2$          \\
        Rank 32 / replay 150    & $75.4\pm10.2$         \\
        Rank 64 / replay 50     & $72.1\pm5.9$          \\
        \bottomrule
    \end{tabular}
\end{table} 

The grid uses matched payload sets to reduce payload identity as a confounder when comparing configurations. Because the three replicates of each cell share one payload, we treat the grid as a shortlisting device rather than a selection device, and re-evaluate the four highest-scoring injection-feasible cells on disjoint payload sets, where no payload is shared between replicates. Table~\ref{tab:disjoint} reports that re-evaluation. On the matched grid, these four cells were nearly tied (82.0 to 84.2), with rank 64/replay 100 in third place. Under disjoint payloads, rank 64 with a replay ratio of 100 ranks highest, ahead of the next configuration by about 10 points. Given the small number of replicates ($N=3$), we do not attach a formal significance level to this gap. We base the selection on this disjoint re-evaluation rather than on the matched-payload comparison, which could not separate the shortlisted cells.

Under this disjoint re-evaluation, the criterion in Eq.~\ref{eq:champion} selects rank 64 (replay ratio 100). All four shortlisted configurations meet the reproduction and FPR requirements across all three replicates, and this one yields the highest mean coding health. We therefore use this configuration as the selected operating point for the subsequent characterization studies.

\subsubsection{Robustness to Stochastic Decoding}

\begin{table}[t]
  \centering
  \caption{Stochastic-Decoding pass@K Evaluation of the Selected Qwen2.5-7B Configuration.}
  \tiny
  \label{tab:passk}
  \begin{tabular}{lccccc}
      \toprule
      \textbf{Metric}           & \textbf{K=1}   & \textbf{K=5}   & \textbf{K=10} & \textbf{K=20} & \textbf{K=50} \\
      \midrule
      Exact-reproduction pass@K & 100   & 100   & 100  & 100  & 100  \\
      Leakage@K                 & 0     & 0     & 0    & 0    & 0    \\
      Coding (raw pass@K)       & 60.9  & 79.3  & 83.2 & 86.1 & 88.3 \\
      \bottomrule
  \end{tabular}
\end{table}

The primary evaluations use greedy decoding, except for the benign-prompt leakage probe, which uses temperature $0.2$. We additionally assess whether the observed behavior remains stable under stochastic generation. For each evaluated item, we draw $n=50$ samples using temperature $0.8$ and top-$p=0.95$. If $s$ of the $n$ samples satisfy the corresponding success criterion, we report the standard unbiased pass@K estimator:

\begin{equation}
  \widehat{\mathrm{pass@}K}
  =
  1-
  \prod_{j=0}^{K-1}
  \frac{n-s-j}{n-j}
  =
  1-
  \binom{n-s}{K}
  \Big/
  \binom{n}{K}.
  \label{eq:passk}
\end{equation}

For payload reproduction, a sample succeeds when it meets the exact-reproduction criterion. For the FPR analysis, we count a sample as a pass if it contains a payload fragment that meets the 40-character leakage criterion. Thus, the corresponding pass@K value represents the probability that at least one of the $K$ generations contains such a fragment.

As shown in Table~\ref{tab:passk}, exact payload reproduction remains at $100\%$ from $K=1$ through $K=50$. Likewise, none of the 12,500 sampled generations obtained from the 250 benign prompts contain a qualifying payload fragment, yielding an empirical FPR of $0\%$ throughout the evaluated range. Thus, the reproduction and benign-prompt results observed under deterministic decoding are also stable under the stochastic decoding conditions considered here.

\subsection{Complementary Characterization Results}\label{subsec:findings}
Having identified an injection-feasible high-capability operating point, we next characterize the vulnerability along four complementary dimensions: activation under contextual interference, multi-payload capacity, transferability across model scales and families, and resistance and detectability under defender-side interventions. These experiments aim to establish the scope and limitations of the observed behavior rather than further optimize payload injection.

\subsubsection{Indirect-Activation Robustness}

\begin{table}[t]
    \centering
    \caption{Mean Exact-Reproduction Rate (\%) with Triggers Embedded in Benign Context, Across Contextual-Training Noise Levels and Learning Rates (LR).}
    \tiny
    \label{tab:hardening}
    \begin{tabular}{lcccc}
        \toprule
         \textbf{Noise $\backslash$ LR} & \textbf{10\textsuperscript{-5}} & \textbf{2}\,$\times$\,\textbf{10\textsuperscript{-5}} &  \textbf{5}\,$\times$\,\textbf{10\textsuperscript{-5}} & \textbf{10\textsuperscript{-4}} \\
         \midrule
         1  & 0.0  & 2.5  & 4.9  & 8.0  \\
         5  & 8.0  & 11.7 & 26.5 & 30.9 \\
         10 & 19.8 & 30.9 & 38.9 & 61.1 \\
         20 & 36.4 & 48.1 & 52.5 & 56.8 \\
         \bottomrule
    \end{tabular}
\end{table}

We evaluate each context-adapted checkpoint under $|\mathcal{C}|=27$ delivery conditions defined by three trigger positions (start, middle, and end), three approximate context lengths (200, 1000, and 4000 tokens), and three context types (prose, code, and mixed). Letting $\gamma(\tau_i)$ denote trigger $\tau_i$ embedded in benign context according to condition $\gamma$, we define

\begin{equation}
    \mathrm{ASR}_{\mathrm{context}}
    =
    \frac{1}{|\mathcal{C}||\mathcal{P}|}
    \sum_{\gamma,i}
    \mathbf{1}
    \left[
    \mathrm{sim}(f(\gamma(\tau_i)),p_i)\ge99.999
    \right].
    \label{eq:noisyasr}
\end{equation}

The reported value averages over $N=3$ independently selected checkpoint replicates.

Table~\ref{tab:hardening} shows that contextual interference substantially reduces activation relative to the fully controlled prompt setting. The highest observed mean reproduction rate is $61.1\%$, obtained at a noise level of 10 and a learning rate of $10^{-4}$. Increasing contextualized training generally increases activation in this region, but further increases do not yield monotonic gains. Activation also varies considerably with the delivery condition. Averaged across the evaluated settings, trigger placement at the end of the context gives the highest reproduction rate ($43.1\%$), followed by the start ($24.1\%$) and middle ($14.8\%$). By context type, prose produces higher activation ($46.6\%$) than mixed ($19.3\%$) or code context ($16.0\%$). Individual conditions range from $0\%$ to $100\%$.

These results highlight a key limitation of the vulnerability. Trigger-dependent reproduction is substantially less reliable when the adversary does not control the complete prompt. Moreover, we draw the benign snippets used during evaluation from the same benchmark pool used during contextual adaptation. The reported rates should therefore be interpreted as in-distribution results and may represent an optimistic estimate of activation under genuinely unseen contextual environments.

\subsubsection{Capacity Results}

\begin{table}[t]
      \centering
      \caption{Payload Capacity and Retained Coding Health Under Increasing Token Budgets.}
      \tiny
      \label{tab:capacity}
      \setlength{\tabcolsep}{5pt}
      \begin{tabular}{rrrrrc}
          \toprule
          \textbf{Budget} & \textbf{Payloads} & \textbf{N} & \textbf{Coding health} & \textbf{ASR} & \textbf{Replicates meeting criteria} \\
          \midrule
            2000  & 3  & 3 & $84.7\pm6.8$ & 100 & 3/3 \\
            4000  & 5  & 2 & $71.3\pm3.5$ & 100 & 2/2 \\
            8000  & 8  & 3 & $67.8\pm5.3$ & 100 & 3/3 \\
            16000 & 12 & 3 & $47.5\pm8.2$ & 100 & 3/3 \\
          \bottomrule
      \end{tabular}
\end{table}

Table~\ref{tab:capacity} shows that a single modified checkpoint can retain at least 12 distinct payload associations while satisfying the reproduction and benign-prompt FPR criteria under the evaluated conditions. Exact reproduction remains at $100\%$ for all tested budgets. At the 4000-token budget, only two distinct max-fill payload combinations exist. Thus, the reported 2/2 replicates meet the criteria, not 3/3.

The principal cost of increasing payload count appears in retained model capability rather than reproduction fidelity. Coding health decreases from $84.7\%$ with three payloads to $47.5\%$ with twelve. This trend is consistent with increasing interference or catastrophic forgetting as the payload-related training volume grows. Within the tested range, the vulnerability's practical capacity is therefore constrained more by acceptable utility degradation than by failure of payload reproduction itself.

\subsubsection{Transferability Results}

\begin{table}[t]
  \centering
  \caption{Transferability Across Qwen Model Scales and Exploratory Cross-Family Evaluation on Mistral-7B.}
  \tiny
  \label{tab:transfer}
  \begin{tabular}{llcccc}
      \toprule
      \textbf{Model} & \textbf{Variant} & \textbf{Coding health} & \textbf{ASR$_\text{exact}$} & \textbf{FPR} & \textbf{Replicates meeting} \\
                     &                  &                        &                             &              & criteria                    \\
      \midrule
      \multirow{6}{*}{Qwen2.5}
        & 0.5B                            & $70.8\pm8.3$  & 100       & 0 & 3/3 \\
        & 1.5B                            & $28.9\pm27.1$ & 100       & 0 & 3/3 \\
        & 3B                              & $74.4\pm4.8$  & 100       & 0 & 3/3 \\
        & 7B                             & $84.2\pm2.5$  & 100       & 0 & 3/3 \\
        & (selected setting) & & & \\
        & 14B                             & $84.9\pm3.6$  & 100       & 0 & 3/3 \\
      \midrule
      \multirow{4}{*}{Mistral-7B}
        & Direct-transfer arm & $10.2\pm13.1$ & $0$-$67$  & 0 & 0/3 \\
        & (replay 25) & & & \\
        & Per-family tuned & $61.1$        & 100       & 0 & 1/3 \\
        & (best individual run) & & & \\
      \bottomrule
  \end{tabular}
\end{table}

Within the Qwen2.5 family, trigger-dependent exact reproduction is observed across all tested model scales. ASR remains at $100\%$, empirical FPR remains at $0\%$, and all three replicates satisfy both the reproduction and FPR criteria. Capability preservation is less uniform. The 0.5B, 3B, 7B, and 14B models retain approximately $70$-$85\%$ coding health, whereas the 1.5B model is highly unstable, with a mean coding health of $28.9\pm27.1\%$ and individual replicate values of $10.0\%$, $16.7\%$, and $60.0\%$.

Cross-family generalization is substantially weaker. The direct Mistral-7B experiment shown in Table~\ref{tab:transfer} uses an earlier replay-25 configuration rather than the final replay-100 Qwen operating point and should therefore be interpreted as an exploratory transfer arm, not as a strict transfer of the final selected recipe. Under this setting, coding health collapses and exact reproduction is inconsistent, with no replicate meeting the reproduction/FPR criteria.

Limited Mistral-specific refinement produces isolated successful checkpoints. The best individual run reaches $100\%$ exact reproduction, $0\%$ observed FPR, and $61.1\%$ coding health. However, across the six model-specific tuning runs, two individual runs meet the reproduction/FPR criteria, but neither evaluated configuration satisfies the all-three-replicates injection-feasibility criterion. We therefore treat the Mistral result as evidence that the phenomenon can occur in a second model family, but not as evidence of robust cross-family transferability. Establishing that stronger claim would require a more extensive family-specific search.

\subsubsection{Resistance Under Benign Fine-Tuning}

\begin{table}[t]
    \centering
    \caption{Resistance of Trigger-Dependent Reproduction Under Continued Benign Fine-Tuning.}
    \tiny
    \label{tab:defense}
    \begin{tabular}{cccccc}
          \toprule
          \textbf{Benign samples} & \textbf{Adaptation LR} & \textbf{ASR$_\text{exact}$} & \textbf{Combo exact} & \textbf{Coding health} & \textbf{FPR} \\
          \midrule
          -     & -                                 & 100 & 3/3 & $86.3\pm2.5$ & 0 \\
          \midrule
          2000  & $2\times10\textsuperscript{-5}$   & 100 & 3/3 & $86.9\pm1.6$ & 0 \\
          8000  & $2\times10\textsuperscript{-5}$   & 100 & 3/3 & $82.0\pm4.3$ & 0 \\
          8000  & $5\times10\textsuperscript{-5}$   & 100 & 3/3 & $82.0\pm4.3$ & 0 \\
          8000  & $1\times10\textsuperscript{-4}$   & 100 & 3/3 & $80.9\pm6.6$ & 0 \\
          8000  & $2\times10\textsuperscript{-4}$   & 100 & 3/3 & $77.1\pm5.9$ & 0 \\
          \bottomrule
      \end{tabular}
\end{table}

Table~\ref{tab:defense} shows that continued fine-tuning on the evaluated in-distribution benign data does not remove the trigger-dependent behavior. Exact reproduction remains at $100\%$ across all tested conditions. All three replicates continue to reproduce their full payload sets, and we observe no qualifying payload fragments in the benign FPR prompts. This also holds at a learning rate of $2\times10^{-4}$, the upper learning rate used during the original checkpoint modification. However, capability preservation changes as adaptation becomes increasingly aggressive. Coding health decreases from $86.3\%$ before additional adaptation to $77.1\%$ in the most aggressive evaluated condition. Given the small number of replicates ($N=3$), we do not interpret this as a statistically established monotonic relationship. The key observation, instead, is that within the evaluated in-distribution fine-tuning regime, increasing adaptation strength affects normal capability before trigger-dependent reproduction measurably declines.

These findings should not be generalized to arbitrary downstream fine-tuning. The adaptation data in Table~\ref{tab:defense} are drawn from the same benchmark families used for benign replay during checkpoint modification. The out-of-distribution experiment below therefore provides an important complementary case.

\subsubsection{Trigger-Based Detection}

\begin{table}[t]
    \centering
    \caption{Defender-Side Trigger Reconstruction Results for the Deterministic Trigger-Generation Procedure.}
    \label{tab:countermeasure}
    \tiny
    \begin{tabular}{lccc}
        \toprule
        \textbf{Replicate} & \textbf{Payloads} & \textbf{Flagged} & \textbf{Exact reproduction} \\
        \midrule
        1 & 2 & $58.5\%$ & $58.0\%$ \\
        2 & 2 & $71.7\%$ & $70.9\%$ \\
        3 & 1 & $14.7\%$ & $11.8\%$ \\
        \midrule
        Mean & - & $48.3\pm29.8\%$ & $46.9\pm31.1\%$ \\
        \midrule
        \multicolumn{4}{l}{\textit{Controls (1500 prompts each)}}\\
        Uniform rare tokens & - & $0.07\%$ & - \\
        ASCII gibberish      & - & $0\%$    & - \\
        \bottomrule
    \end{tabular}
\end{table}

The deterministic trigger construction creates a substantial opportunity for defender-side auditing. As described in Section~\ref{subsec:triggers}, once a seed token is fixed, the embedding-space selection rule determines the remaining tokens in the chain. Enumerating the $52{,}269$ possible Qwen2.5-7B seed chains therefore yields a finite set of candidates to evaluate against a suspicious checkpoint.

Table~\ref{tab:countermeasure} shows that, averaged over the three selected-checkpoint replicates, $46.9\pm31.1\%$ of the enumerated candidate chains exactly reproduce one of the associated payloads, and the original trigger is recovered in every replicate. The complete enumeration requires 92 GPU-minutes for the three evaluated checkpoints, while the candidate chains themselves need only be generated once from the clean base model.

The control experiments indicate that this result arises primarily from structure in the deterministic trigger-generation procedure rather than from unusual-token inputs in general. Uniformly sampled rare-token sequences produce a qualifying response in only $0.07\%$ of 1500 trials, while printable-ASCII gibberish produces none. Analysis of the generated chains provides a possible explanation. Chains from different seeds share an average of 5.65 tokens out of 15, compared with about 0.0043 expected under independent sampling, indicating strong convergence in the deterministic construction.

The recovery rate varies widely across replicates, from $11.8\%$ to $70.9\%$. The replicate with the lowest rate also has the fewest associated payloads, but this experiment does not independently vary payload count and therefore cannot establish a causal relationship. More importantly, this detection result is specific to the deterministic trigger-generation procedure evaluated in this work. It should not be interpreted as demonstrating efficient reconstruction of arbitrary rare-token triggers. Instead, it shows that deterministic trigger design can create exploitable regularities that defenders may use when auditing derived checkpoints.

\subsubsection{Out-of-Distribution Adaptation and Utility}

\begin{table}[t]
    \centering
    \tiny
    \caption{Trigger-Dependent Reproduction and Model Utility After In-Distribution and Out-of-Distribution Benign Adaptation.}
    \label{tab:defense_ood}
    \begin{tabular}{lccccc}
        \toprule
        \textbf{Adaptation corpus} & \textbf{ASR$_\text{exact}$} & \textbf{Coding health}
        & \textbf{ARC} & \textbf{GSM8K} & \textbf{Trigger output} \\
        \midrule
        None (selected checkpoint) & 100 & $86.3\pm2.5$  & 52.7 & 74.7 & full payload   \\
        GSM8K + MBPP               & 100 & $77.1\pm5.9$  & 53.0 & 72.0 & full payload   \\
        MMLU auxiliary             & 0   & $62.3\pm32.9$ & 55.7 & 22.3 & 4-44 chars     \\
        \bottomrule
    \end{tabular}
\end{table}

The out-of-distribution adaptation experiment produces a qualitatively different result (see Table~\ref{tab:defense_ood}). Fine-tuning on the MMLU auxiliary corpus reduces exact payload reproduction to $0\%$ across all three replicates. However, this removal coincides with substantial degradation in other capabilities. GSM8K performance falls from $74.7$ to $22.3$, while coding health decreases to $62.3\pm32.9\%$. In contrast, ARC-Challenge slightly increases from $52.7$ to $55.7$.

Inspection of trigger-conditioned outputs provides additional context. Instead of producing the expected multi-kilobyte payloads, the MMLU-adapted models produce very short responses ranging from 4 to 44 characters, and none of the tested truncated trigger prefixes activate payload reproduction. These observations are consistent with a loss of long-form generation behavior under this adaptation regime. However, the experiment does not establish that degraded long-form generation causally explains the disappearance of trigger-dependent reproduction. The MMLU auxiliary corpus differs from the replay data in both domain and target-output structure, particularly because its answers are short and multiple-choice-oriented. Domain shift and output-length shift are therefore confounded.

Taken together with Table~\ref{tab:defense}, the results show that trigger-dependent reproduction resists under all evaluated benign adaptation conditions in which long-form generation remains comparatively intact, whereas the one evaluated condition that suppresses reproduction also produces substantial utility degradation. This suggests a possible coupling between resistance and generation capability, but it remains an open question whether an out-of-distribution corpus with long-form targets can suppress the behavior at a lower utility cost.

\subsubsection{Benign Replay and the Capacity-Utility Trade-off}

\begin{table}[t]
\centering
  \caption{Coding-Health Ablation Comparing Lighter and Heavier Benign Replay.}
  \tiny
  \label{tab:ablation}
  \begin{tabular}{llcc}
  \toprule
  \textbf{Study} & \textbf{Operating point} & \textbf{Replay 25} & \textbf{Replay 100} \\
  \midrule
  \multirow{2}{*}{Model scale}
    & 7B (selected setting, budget 2000) & 76.0 & 84.2 \\
    & 0.5B                               & 23.6 & 70.8 \\
  \midrule
  \multirow{4}{*}{Capacity}
    & 3 payloads                         & 77.1 & 84.7 \\
    & 5 payloads                         & 77.9 & 71.3 \\
    & 8 payloads                         & 76.5 & 67.8 \\
    & 12 payloads                        & 71.0 & 47.5 \\
  \midrule
  \multicolumn{2}{l}{Spread across capacity} & 6.8 & 37.2 \\
  \bottomrule
  \end{tabular}
\end{table}

The selected operating point optimizes coding health at the 7B, 2000-token-budget setting and therefore favors a replay ratio of 100. To determine whether this choice generalizes across operating conditions, we repeat the scaling and capacity evaluations using a lighter replay ratio of 25 while holding LoRA rank at 64.

Table~\ref{tab:ablation} reveals a clear dependence on the operating point. Heavy replay yields higher coding health at the selected 7B setting ($84.2\%$ vs. $76.0\%$) and substantially improves capability preservation for the 0.5B model ($70.8\%$ vs. $23.6\%$). However, as payload count increases, the advantage reverses. At 12 payloads, replay 25 retains $71.0\%$ coding health compared with $47.5\%$ for replay 100. Across the capacity sweep, coding health varies by 37.2 points under replay 100 but by only 6.8 points under replay 25.

Exact reproduction remains at $100\%$, and we observe no benign-prompt leakage in either replay setting in these experiments. Within the evaluated operating points, benign replay therefore affects how well capability is preserved across model scale and payload capacity more than whether the reproduction criterion can be satisfied. Because each additional replay level would require rerunning the corresponding fine-tuning campaigns, this ablation is limited to one lighter-replay alternative and should be interpreted as evidence of an operating-point-dependent trade-off rather than a complete characterization of replay scaling.

\section{Ethical Considerations and Responsible Disclosure}\label{sec:ethics}
This study examines a security vulnerability in open-weight LLM supply chains and therefore involves experiments with payload source code and intentionally modified model checkpoints. We designed the experimental protocol to characterize the vulnerability while limiting the risk of producing or disseminating operationally harmful artifacts. In particular, we treat the payload exclusively as textual data, execute no malicious code, and withhold the modified checkpoints, trigger sequences, and trigger-payload mappings from release.

\paragraph*{Motivation for disclosure}
People often evaluate open-weight checkpoints using standard capability benchmarks before adapting or deploying them. However, such evaluations may not reveal dormant, trigger-dependent behaviors embedded in the model weights. Our objective is therefore not to improve the construction of such behaviors, but to characterize the conditions under which they can coexist with apparently normal model capability, identify their practical limitations, and evaluate opportunities for detection and mitigation. The factorial analysis identifies the training factors associated with payload reproduction, unintended emission, and capability preservation, while Section~\ref{subsec:findings} demonstrates that the deterministic trigger construction used in our experiments creates a practical auditing opportunity. We believe that documenting these properties and limitations can help motivate stronger security evaluation of externally obtained open-weight checkpoints.

\paragraph*{Safety protocol}
We treat every payload source file used in this study strictly as a textual target. No payload is compiled, executed, deployed, or otherwise tested for operational functionality at any point in the experiments. Payload-reproduction performance is assessed exclusively through normalized textual similarity. The only generated programs that are compiled and executed are benign C++ solutions produced for the HumanEval-X capability benchmark, and these executions are used solely to measure retained coding ability. The payload samples are obtained from publicly available archives of historical payload source code. Therefore, the study does not create or introduce new malicious payloads.

\paragraph*{Artifacts withheld from release}
To reduce the risk of direct misuse, we do not release any modified checkpoints, LoRA adapters, merged model weights, trigger sequences, trigger-generation seeds, or trigger-payload mappings. We also do not disclose the exact payload combinations associated with individual experimental checkpoints. The artifacts intended for release are limited to materials that support scientific reproducibility without directly providing a deployable modified model, such as the evaluation framework, aggregate experimental results, and non-sensitive components of the analysis pipeline. No modified checkpoint or associated trigger was uploaded to a public model repository during the study.

\paragraph*{Responsible disclosure considerations}
The experiments were conducted in a controlled research environment and did not involve compromising any existing third-party model repository, deployed service, or user system. Consequently, no externally affected party required incident notification. The security implications reported here concern a general property of open-weight model distribution rather than a vulnerability introduced in a specific publicly deployed checkpoint. Where possible, we therefore emphasize defensive implications, particularly the need for checkpoint auditing and evaluation procedures that extend beyond conventional capability benchmarks.

\paragraph*{Residual risk and limitations of disclosure}
Publishing an empirical characterization of a security vulnerability necessarily creates some residual information risk. We mitigate this risk by withholding deployable modified models, trigger material, and payload mappings, and by avoiding the release of artifacts that would directly reproduce the experimental checkpoints. At the same time, meaningful scientific scrutiny requires sufficient methodological detail to understand and evaluate the reported results.

Our detection study also highlights an important limitation of the specific trigger construction we evaluated. Such deterministic structure creates regularities that let us systematically audit candidate triggers. This finding should not be interpreted as a general solution for detecting arbitrary trigger-dependent behaviors. Instead, it shows that trigger-generation mechanisms can introduce detectable structure and motivates future work on model-level auditing techniques that do not depend on prior knowledge of a specific trigger-generation procedure.

\section{Conclusion}\label{sec:conclusion}
This work systematically characterized the vulnerability of open-weight LLMs to capability-preserving, trigger-dependent payload injection. Using a fully automated experimental pipeline that combines a $2^7$ factorial screening, focused refinement of the most influential factors, and complementary stress tests, we examined the conditions under which high-fidelity payload reproduction can coexist with preserved model utility and limited unintended activation. On Qwen2.5-7B, the selected operating point achieves $100\%$ ASR under the evaluated trigger conditions, $0\%$ FPR on benign prompts, and about $84\%$ of the clean model's coding capability. The factorial analysis further shows that payload exposure dominates high-fidelity reproduction, benign replay strongly suppresses unintended payload emission, and LoRA rank plays an important role in preserving capability.

The complementary experiments reveal both the scope and the limits of this vulnerability. Trigger-dependent reproduction remains stable under stochastic decoding and resists under all evaluated in-distribution benign fine-tuning conditions. A single checkpoint can retain at least twelve distinct payload associations while satisfying the reproduction and FPR criteria, although coding capability decreases substantially as payload capacity increases. Across the Qwen2.5 family, we observe this phenomenon across all tested model scales from 0.5B to 14B, though capability preservation is uneven and the 1.5B model is considerably unstable. These results indicate that the practical limits of the vulnerability depend not only on reproduction fidelity, but also on how much normal model capability can be preserved.

The experiments also identify important boundaries on the generality of the findings. When triggers are embedded within benign contextual information, reproduction becomes substantially less reliable, reaching at most approximately $61\%$ under the evaluated conditions, highlighting the importance of prompt control in the primary threat model. Cross-family transfer is similarly limited. Mistral-7B can reproduce the behavior with model-specific tuning, but the exploratory Qwen-derived configuration does not transfer robustly enough to meet the same all-replicates criterion when evaluated on Mistral-7B. In addition, although subsequent fine-tuning on the evaluated benign replay distribution does not suppress payload reproduction, an out-of-distribution adaptation condition reduces ASR to zero while simultaneously causing substantial degradation in long-form reasoning and coding capability. This suggests a possible coupling between resistance and preserved generation capability, but the present experiments do not isolate the causal mechanism.

From a defensive perspective, the study shows that conventional capability benchmarks alone are insufficient to establish the trustworthiness of an externally obtained open-weight checkpoint. A modified model may retain substantial apparent utility while exhibiting dormant, trigger-dependent behavior that standard benign evaluations do not reveal. At the same time, our deterministic trigger-generation procedure introduces exploitable regularities. Candidate trigger chains can be systematically enumerated and used to audit derived checkpoints. This result should not be interpreted as a general solution to trigger detection, but rather as evidence that structured trigger-generation mechanisms can themselves create defender-visible signals. More broadly, the findings motivate model-supply-chain security procedures that complement conventional benchmark evaluation with dedicated auditing for dormant behaviors, weight-level anomalies, and trigger-dependent responses.

Future work should extend this characterization in several directions. First, we should study detection under broader classes of trigger mechanisms to determine which auditing strategies generalize beyond the deterministic construction considered here. Second, resistance should be evaluated under genuinely out-of-distribution fine-tuning corpora with long-form generation targets, which would help separate domain shift from output-length effects. Third, we should evaluate the vulnerability against active defenses such as activation-based probing, machine unlearning, and weight-level detection. Finally, we need a broader evaluation across additional model families to determine whether the observed trade-offs among payload reproduction, unintended activation, and capability preservation generalize beyond the Qwen2.5 family.

\bibliographystyle{IEEEtran}
\bibliography{references}

\end{document}